\documentclass[referee]{raa}
\usepackage{times}             
\usepackage{natbib}
\usepackage{amssymb,amsmath}
\bibpunct{(}{)}{;}{a}{}{,}
\usepackage{graphicx}
\usepackage{xcolor}
\usepackage{multirow}
\usepackage[T1]{fontenc}
\usepackage{newtxtext, newtxmath}
\usepackage{float}
\usepackage{longtable}
\usepackage{enumitem}
\usepackage{longtable,listings}
\usepackage[flushleft]{threeparttable}
\usepackage{parcolumns, hyperref}
\def\obj{AT2021mhg}

\begin{document}

\title{A new candidate for repeating partial tidal disruption events in AT2021mhg}

\author{Xue-Guang Zhang
\inst{1}
}

\institute{
Guangxi Key Laboratory for Relativistic Astrophysics, School of Physical Science and 
Technology, GuangXi University, Nanning, 530004, P. R. China \ \ \ \email{xgzhang@gxu.edu.cn}}

\date{}

\abstract{In this manuscript, AT2021mhg is reported as a candidate for repeating partial tidal disruption events 
(rpTDEs), due to a re-brightening flare detected 695days after the first flare. Timescales of $t_{1/2,rise}$ and 
$t_{1/2,decline}$ through the two flares in ZTF r-band, are consistent with those of other optical TDEs, supporting 
the flares related to central TDEs. Furthermore, by comparing the timescales $t_{1/2}=t_{1/2,rise}+t_{1/2,decline}$ 
of the flares in AT2021mhg with those from theoretical templates of fallback rates for TDEs, central repeating 
partial TDEs are preferred, as the derived impact parameters smaller than the critical value for partial TDEs. 
Additionally, we applied theoretical TDE models with and without considering the same individual star repeatedly 
tidally disrupted. The best-fit results yield a central black hole mass largely consistent with the value from 
the M-sigma relation, while the inferred impact parameters align closely with the estimates obtained from the 
flare timescale properties. These findings further confirm the two flares associated with partial TDEs in \obj. 
After considering rpTDEs of the same individual star providing comprehensive explanations for both events, rpTDEs 
of the same star is favored in \obj. According to the period of 695days, to detect the next 
flare around Feb. 2027 should provide robust evidence to support or to be against the rpTDEs of the same star in 
AT2021mhg.   
}

\authorrunning{Zhang X. G.}            
\titlerunning{rpTDEs in AT2021mhg}

\maketitle

\section{Introduction}

	AT2021mhg (RA=4.9287, DEC=29.3168, at $z=0.073$) was initially identified as a tidal disruption event (TDE) 
in \citet{cd21}, through its long-term optical variability properties. And then, in \citet{yr23}, AT2021mhg has been 
extensively analyzed as a typical optical TDE, with its central BH mass estimated as $1.3\times10^6{\rm M_\odot}$ through 
the known M-sigma relation \citep{kh13}. However, after carefully checked its long-term light curves, strong clues support 
AT2021mhg as a good candidate for repeating partial TDEs (rpTDEs), due to its re-brightened flare about 695 days after 
the first flare. Such rpTDEs have been reported and discussed in AT2020vdq \citep{sr25, zh25b}, ASASSN-14ko \citep{ps21, 
ps23}, eRASSt J045650.3-203750 \citep{lr23, lr24}, AT2022dbl \citep{lw24, ma25}, AT2018fyk \citep{wc23, pc24}, AT2021aeuk 
\citep{bd24, sj25}, AT2022sxl \citep{jw25}, IRAS~F01004-223 \citep{sj24}, AT2023uqm \citep{ww26}, etc.

	Actually, TDEs and supernovae (SNs) exhibit some similarity in their optical light curve variability, such as 
the known candidate ASASSN-15lh firstly classied as a SN in \citet{ds16} and then identified as a TDE in \citet{lf16}. 
On studying repeated flares should deliver sufficiently robust clues for cleanly breaking the classification degeneracy 
between TDEs and SNs, mainly because core-collapse SNs as one-off catastrophic events have no physical channel for them 
to produce repeated outbursts after the initial explosion. Therefore, although in \citet{sr25}, AT2021mhg has its second 
flare to be explained by a probable SN, especially through applications of a SN to model its optical spectrum observed 
36days after the second peak. If discussions on AT2021mhg can lead to a next expected flare in 2027, identifying 
AT2021mhg as a rpTDEs should be preferred. And such discussions on sustained flares as those in AT2021mhg could provide 
contributions to reliability of rpTDEs identifications in time-domain surveys.

	Based on theoretical simulations in \citet{gr13, gs19, lc20, ry20, sp24, ly25}, rpTDEs occur with the impact 
parameter $\beta$ below the critical value around 2. For a star tidally disrupted by the central supermassive black hole 
(SMBH) with $\beta<2$, a reminder still bound to the SMBH will be for re-disruptions leading to re-brightened flares. 
Especially, when $\beta$ is smaller than $\sim$1, the mass of the reminder is only a bit smaller than that of the 
original star tidally disrupted, leading to almost similar profiles of the repeated flares, such as the results in 
ASASSN-14ko. The simulations indicate rpTDEs more common than we expected.

	Moreover, in \citet{yr23, yr25}, through best descriptions to the TDEs related flares, timescales of 
$t_{1/2,rise}$ and $t_{1/2,decline}$ (to rise and decline from maximum and half maximum in luminosity space) related to 
physical accreting process can be clearly measured, leading to linear correlation between $t_{1/2,rise}$ and $t_{1/2,decline}$. 
In this manuscript, properties of such timescales could be applied to independently determine the impact parameter in 
AT2021mhg, to support central partial TDEs. Until now, there are only a few rpTDEs, more candidates for rpTDEs should 
provide further clues to support whether rpTDEs are more common than expected as recently discussed in \citet{ma25, sr25}.

	rpTDEs related to the same individual star is still an open question. In AT2022dbl \citep{ma25}, the rpTDEs of the 
same individual star can be preferred. However, in AT2020vdq \citep{zh25b}, due to very different light curve profiles of 
the two flares, rather than the same individual star but a binary star system \citep{ml15} should be preferred. Therefore, 
on studying rpTDEs candidates should enlarge the rare subclass of TDEs of binary star systems. To check whether the 
proposed rpTDEs of the same individual star is preferred in \obj~ is one of our main objectives of this manuscript. The 
manuscript is organized as follows. Section 2 gives our main results and necessary discussions on the flares in AT2021mhg 
through light curves from the Zwicky Transient Facility (ZTF) \citep{ref8, ref9}. Section 3 gives our main conclusions. 
Throughout the manuscript, we have adopted the cosmological parameters of $H_{0}=70{\rm km\cdot s}^{-1}{\rm Mpc}^{-1}$, 
$\Omega_{\Lambda}=0.7$ and $\Omega_{\rm m}=0.3$.

\section{Main results and necessary discussions}

\begin{figure}
\centering\includegraphics[width = 7.5cm,height=10cm]{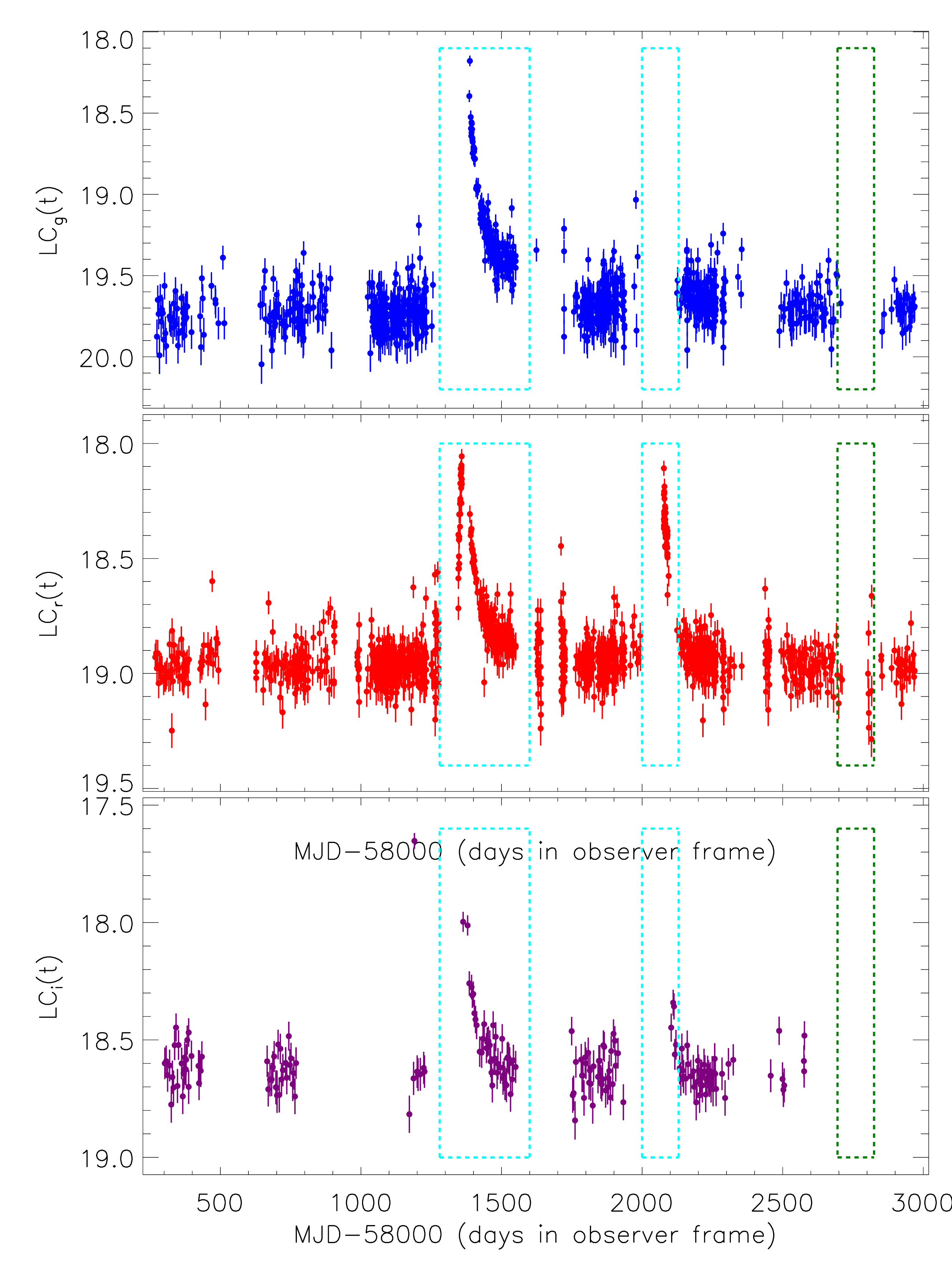}
\centering\includegraphics[width = 7cm,height=10cm]{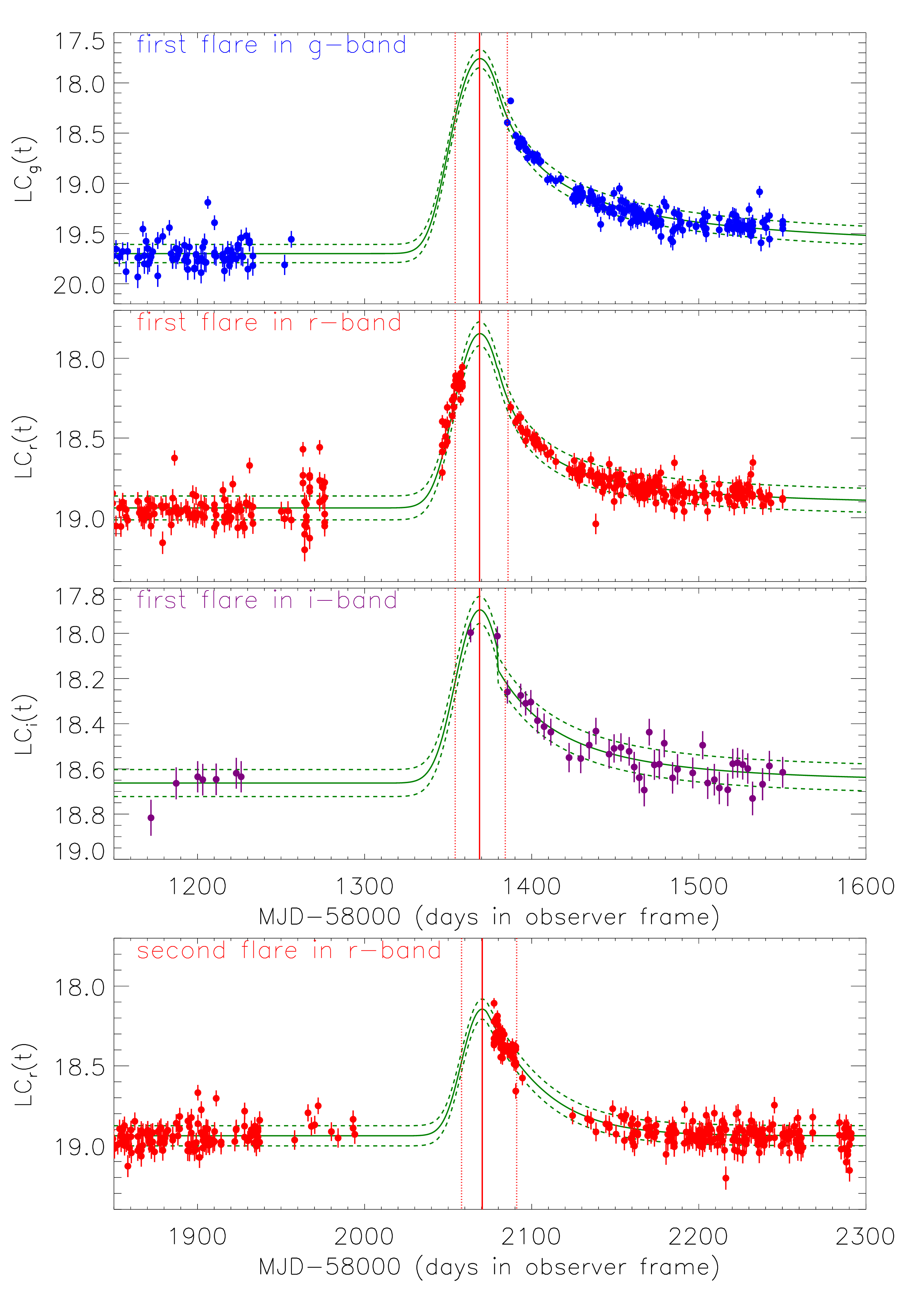}
\caption{Left panels show the gri-band light curves, with cyan squares marking regions for the expected two flares, with dark green square marking region for the expected third flare. Right panels show the descriptions 
(solid dark green lines) and corresponding 1 RMS scatters (dashed dark green lines) to the flares by Gaussian rise 
and power-law decay functions. In right panels, vertical red solid and dotted lines mark positions of peak bright and 
half maximum of $LC_{k,TDE}(t)$.}
\label{lmc}
\end{figure}

\begin{figure}
\centering\includegraphics[width = 7cm,height=4.5cm]{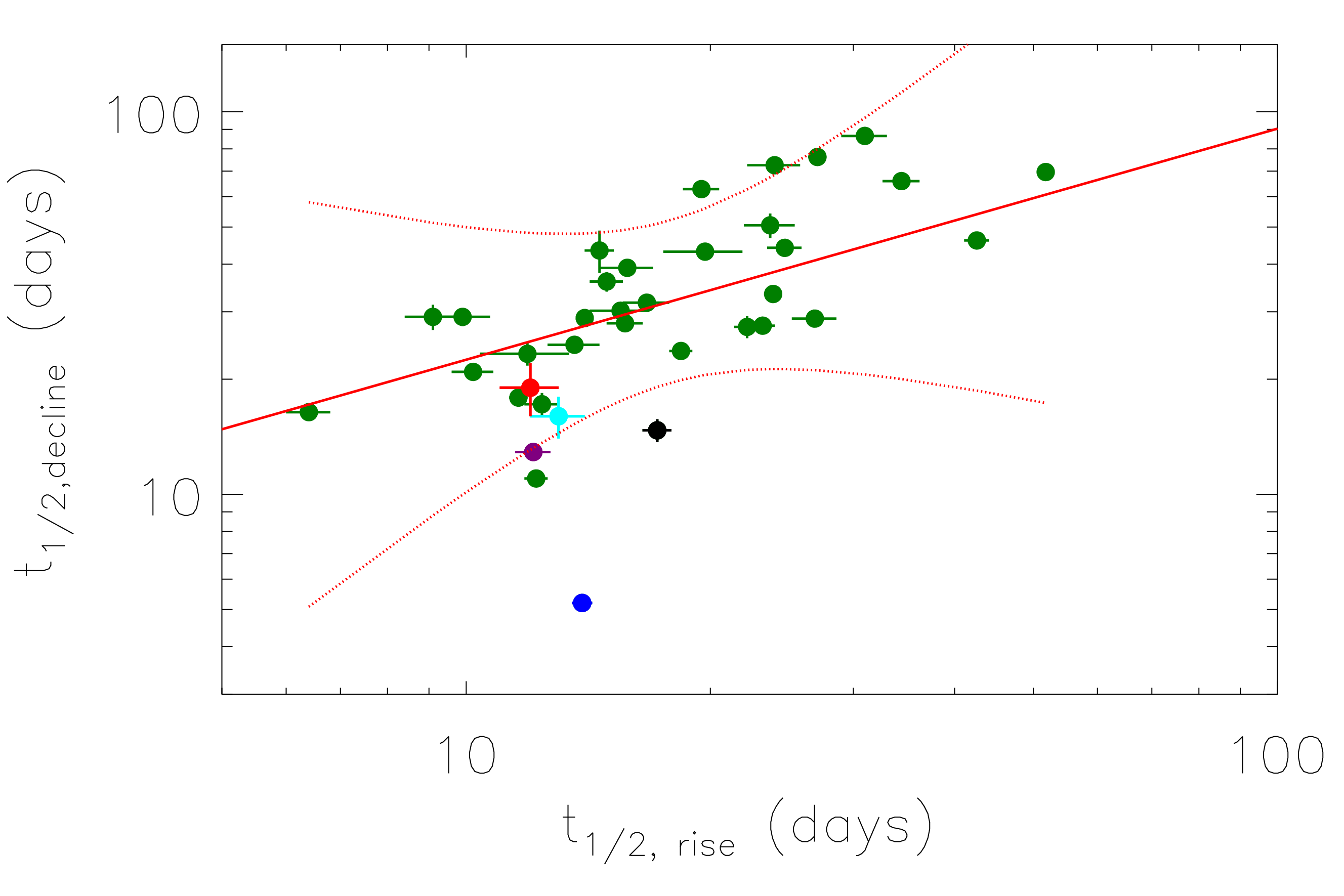}
\centering\includegraphics[width = 7cm,height=4.5cm]{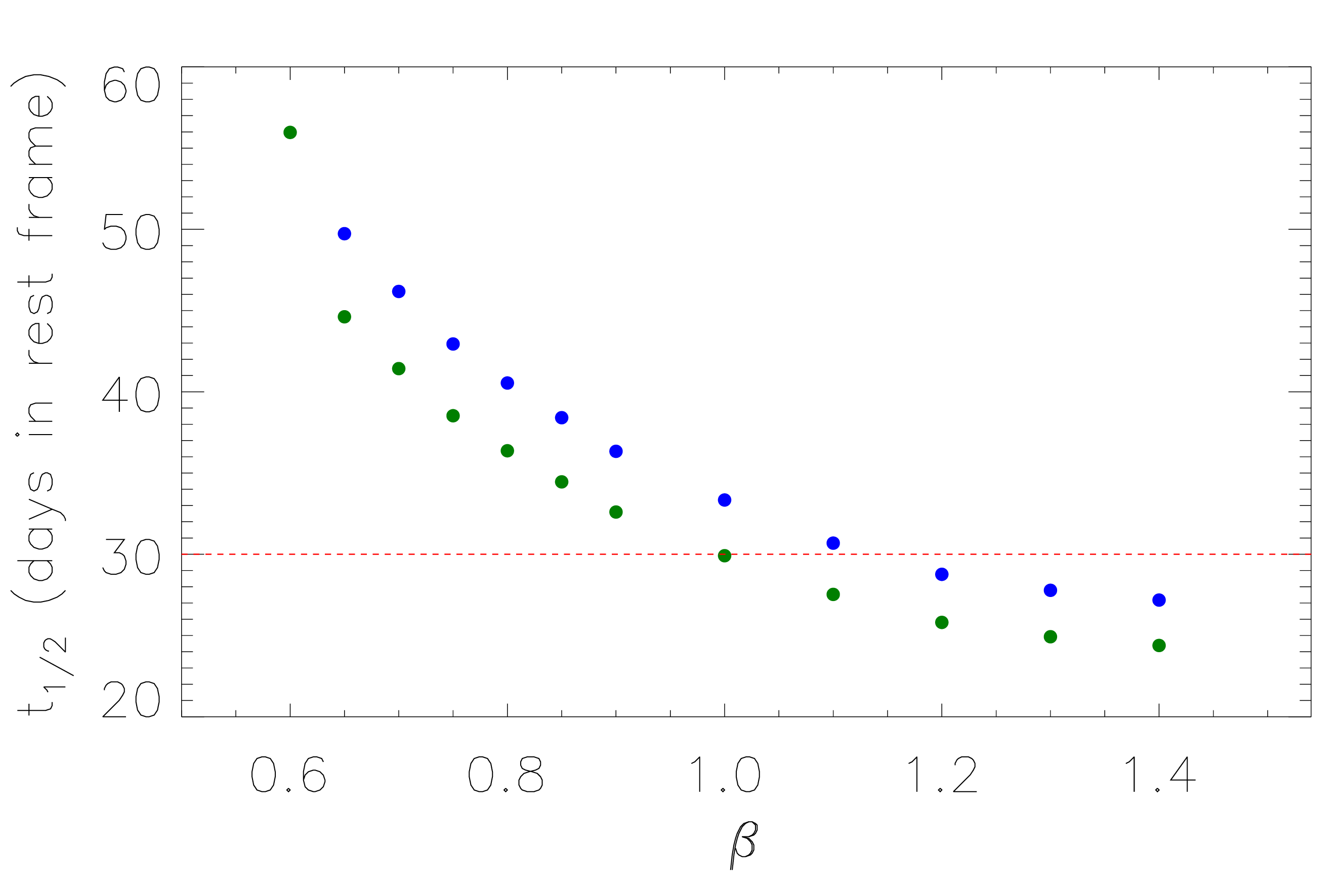}
\caption{Left panel shows the correlation between $t_{1/2,rise}$ and $t_{1/2,decline}$. Solid circle plus error bars in blue 
and in purple show the results of AT2020wey in \citet{yr23}, and the modified results in our recent paper \citep{zh26}, 
solid circle plus error bars in black and in dark green show the results of \obj~ and the other 31 TDEs in \citet{yr23}. 
Solid circle plus error bars in cyan and in red show the results of the first flare and the second flare in \obj~ in this 
manuscript. Solid and dotted lines in red show the best fitting results and corresponding 3$\sigma$ confidence bands. Right 
panel shows the dependence of $t_{1/2}$ on $\beta$, with solid circles plus error bars in dark green and in blue showing 
results on $M_*=1{\rm M_\odot}$ and $M_*=2{\rm M_\odot}$. Horizontal red dashed line marks $t_{1/2}=30$ days.}
\label{rd}
\end{figure}

\begin{figure*}
\centering\includegraphics[width = 15cm,height=4cm]{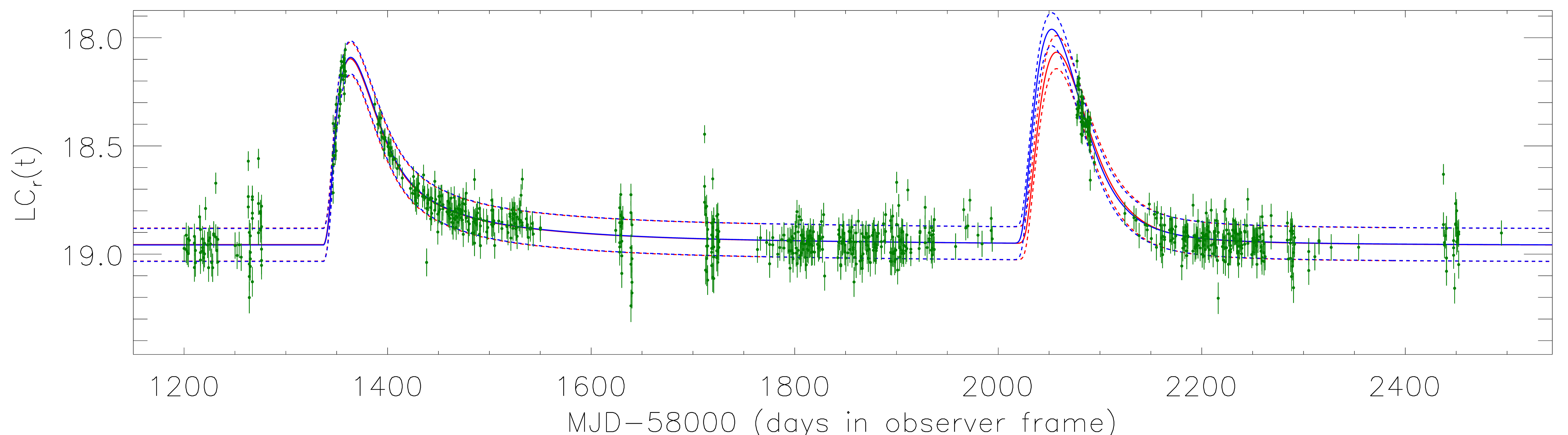}
\centering\includegraphics[width = 15.2cm,height=3cm]{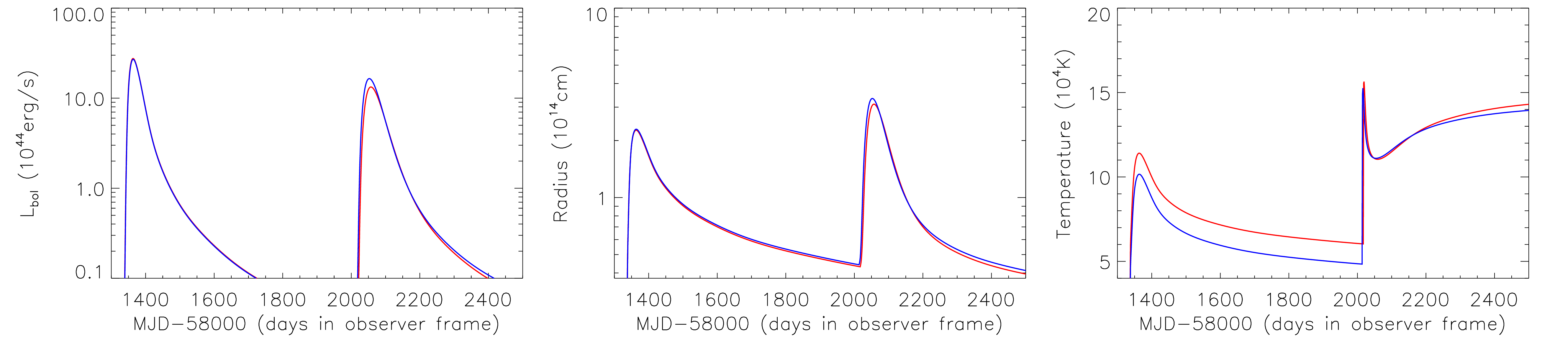}
\caption{Top panel shows the theoretical TDEs model determined best descriptions to the two flares in r-band. Solid and 
dashed lines in red and in blue show the best descriptions and 1 RMS scatters with $M_{*1}$ different from $M_{*2}$ and 
with $M_{*1} = M_{*2}$, respectively. Bottom panels show the theoretical TDEs model expected evolutions of bolometric 
luminosity and of photosphere radius and of photosphere temperature. In each bottom panel, solid red line and solid blue 
line show the results with $M_{*1}$ different from $M_{*2}$ and with $M_{*1} = M_{*2}$, respectively.}
\label{tde}
\end{figure*}

\begin{figure*}
\centering\includegraphics[width = 15cm,height=6.6cm]{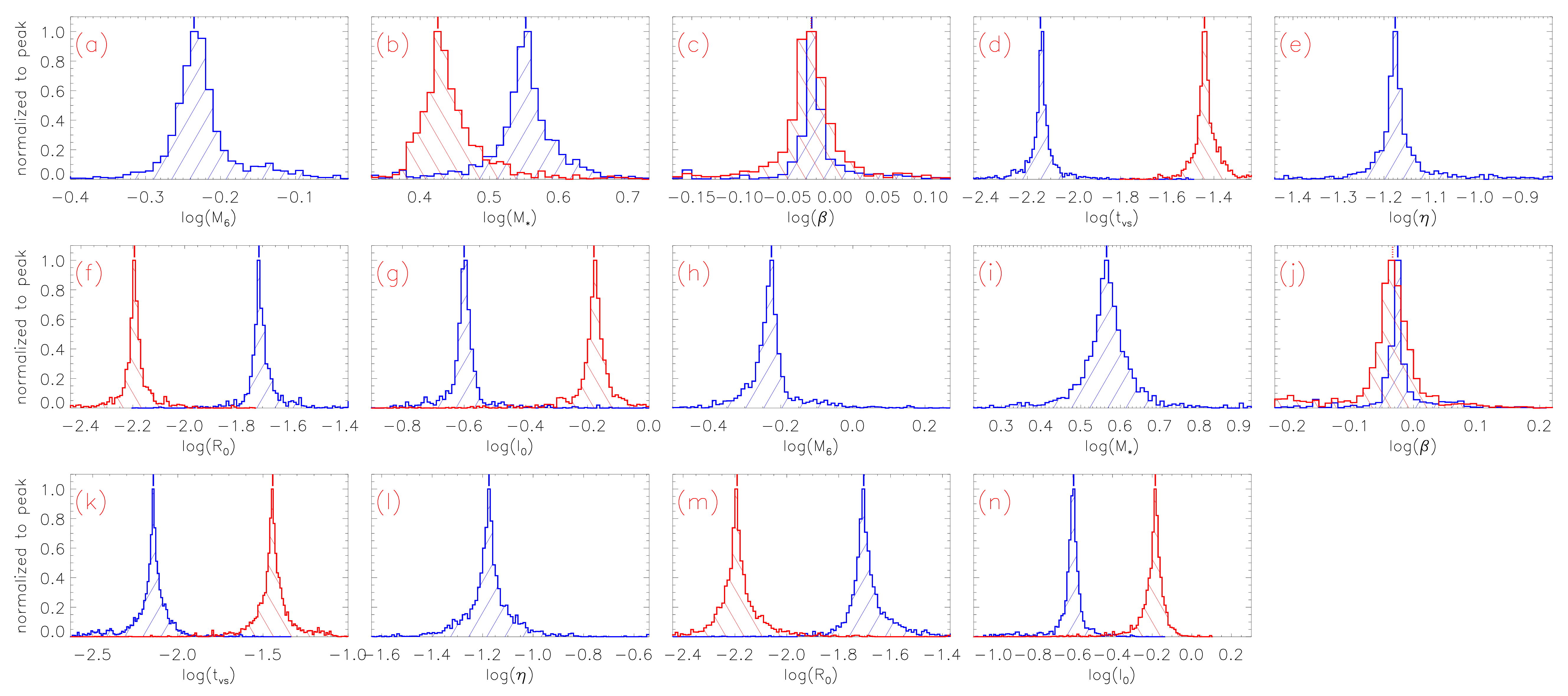}
\caption{Posterior distributions of the theoretical TDEs model parameters. The panels (a)-(g) and (h)-(n) show the results 
with $M_{*1}$ different from $M_{*2}$ and with $M_{*1} = M_{*2}$, respectively. In the panels including two histograms, 
the histogram filled by blue lines and by red lines show the results for the first flare and for the second flare, 
respectively. In each panel, the vertical solid line in top region mark the peak position of the histogram in the same color.}
\label{par}
\end{figure*}

	The $gri$-band light curves $LC_{gri}(t)$ of AT2021mhg in Fig.~\ref{lmc} in magnitude space are selected from 
ZTF cataloged photometry. The first flares around MJD-58000~$\sim$~1350days (with MJD=58000 as the zero point, and 1350 
as the offset from the zero point) can be apparently detected in gri-band. However, after carefully checked the r-band 
light curve $LC_{r}(t)$, there is a second flare around MJD-58000$\sim$2050 days. The second flare cannot be detected 
in $gi$-band, mainly due to lost observations around MJD-58000~$\sim$~2050days in \obj. Meanwhile, light curves in flux 
space are also selected from the ZTF forced photometry \citep{ml23} and shown in Fig.~\ref{ap1} in the Appendix. 
Furthermore, we also tried to select available light curves from the other sky survey projects of ATLAS, ASAS-SN, 
Pan-STARRS and TESS through the public SNAD ZTF Viewer\footnote{\url{https://ztf.snad.space}} \citep{mk23}. Unfortunately, 
there are no available light curves from the other projects. Therefore, there are no further discussions on light curves 
from the other projects.

	Light curve profiles of the two flares can be firstly checked by a Gaussian rise and a power-law decay as done 
in \citet{yr23, zh26}. Here, due to $LC_{k}(t)~(k=g, r, i)$ in magnitude space including host galaxy contributions 
$LC_{k, H} (k=g, r, i)$ (a constant value) besides TDEs contributions $LC_{k, TDE}(t) (k=g, r, i)$, based on the modified 
equations in \citet{yr23, zh26}, in order to describe $LC_{k}(t)$, the corresponding model functions are  
\begin{equation}
\begin{split}
	LC_{k,TDE}(t)~&=~\left\{
\begin{aligned}
	&A~-~2.5\log(G([t_0, \sigma_0, f_0])) \ \ \ (t\le t_c) \\
	&B~-~2.5\log((t - t_1)^\gamma) \ \ \ \ \ \ \ \ (t\ge t_c)
\end{aligned}
\right.
\\
LC_{k}(t)~&=~-2.5\log(10^{-0.4\times LC_{k,TDE}(t)} + 10^{-0.4\times LC_{k, H}})
\end{split}
\end{equation}
with $G([t_0, \sigma_0, f_0])$ as a Gaussian function with $t_0$, $\sigma_0$ and $f_0$ as mean, second moment and area 
covered by the Gaussian curve. Here, as done in \citet{zh26}, we have accepted $A$ and $B$ as tied model parameters, and 
$t_0$ not fixed to $t_c$. Then, the best descriptions to the flares are determined by the known maximum likelihood method 
combined with Markov Chain Monte Carlo (MCMC) technique \citep{fh13}, and shown in right panels of Fig.~\ref{lmc} with 
$\chi^2/dof\sim1.8$. Here, the functions with 21 free model parameters (as listed in Table~1) are applied to simultaneously 
describe the first flares in gri-band of \obj, after accepted the same $t_c$, $t_0$ and $\sigma_0$ for the $LC_{k,TDE}(t)$ 
in gri-band, to prove the first flares having the same starting time and the same time for peak bright. The best 
descriptions to the second flare in the r-band are determined individually by the same procedure with 9 free model 
parameters, but accepted the determined $t_0$ and $t_c$ for the first flare plus 695 days as the starting values of $t_0$ 
and $t_c$. 

\begin{table}
\caption{Parameters to describe the flares}
\label{a1}
	\begin{tabular}{cllll|clll}
\hline\hline
\multicolumn{5}{c}{parameters of the model functions} &  \multicolumn{4}{c}{Parameters of 
		the theoretical TDEs model} \\
\hline
A   & 20.6$\pm$0.5 & 21.1$\pm$0.6 & 21.2$\pm$0.6 & 21.2$\pm$0.8  & 
	$\log(M_6)$  &  -0.23  & $-0.24_{-0.02}^{+0.05}$ & $-0.23_{-0.02}^{+0.02}$ \\
$t_c$ & 1380$\pm$18 & 1380* & 1380* & 2075$\pm$22 & 
	$\log(M_{*1})$ &  0.56 & $0.55_{-0.02}^{+0.02}$ & $0.57_{-0.03}^{+0.03}$ \\
$t_0$ & 1369$\pm$6 & 1369* & 1369* & 2064$\pm$19 & 
	$\log(M_{*2})$ & 0.44 & $0.43_{-0.03}^{+0.02}$ & \dots \\
$\sigma_0$ & 12.6$\pm$0.9 & 12.6* & 12.6* & 14.8$\pm$0.9 & 
	$\log(\beta_1)$ & -0.02 & $-0.03_{-0.01}^{+0.01}$ & $-0.03_{-0.01}^{+0.01}$ \\
$f_0$ & 375$\pm$12 & 389$\pm$14 & 326$\pm$10 & 516$\pm$28 & 
	$\log(\beta_2)$ & -0.03 & $-0.03_{-0.01}^{+0.02}$ & $-0.03_{-0.02}^{+0.03}$ \\
B & 15.1$\pm$0.4 & 14.5$\pm$0.5 & 8.9$\pm$0.4 & -761$\pm$33 & 
	$\log(t_{vs1})$ & -2.14 & $-2.14_{-0.01}^{+0.02}$ & $-2.14_{-0.02}^{+0.03}$ \\
$t_1$ & 1364$\pm$4 & 1361$\pm$6 & 1311$\pm$6 & -400$\pm$16 & 
	$\log(t_{vs2})$ & -1.44 & $-1.44_{-0.02}^{+0.02}$ & $-1.44_{-0.03}^{+0.02}$ \\
$\gamma$ & -1.1$\pm$0.1 & -1.3$\pm$0.2 & -2.2$\pm$0.6 & -92$\pm$13 & 
	$\log(\eta)$ & -1.18 & $-1.18_{-0.01}^{+0.02}$ & $-1.17_{-0.02}^{+0.01}$ \\
$LC_H$ & 19.70$\pm$0.01 & 18.94$\pm$0.01 & 18.66$\pm$0.03 & 18.94$\pm$0.01 & 
	$\log(R_{01})$ & -1.71 & $-1.71_{-0.02}^{+0.02}$ & $-1.70_{-0.03}^{+0.02}$	\\
 & & & & & 
	$\log(R_{02})$ & -2.19 & $-2.19_{-0.02}^{+0.01}$ & $-2.19_{-0.02}^{+0.02}$ \\
 & & & & &
	$\log(l_{01})$ & -0.60 & $-0.60_{-0.02}^{+0.02}$ & $-0.59_{-0.03}^{+0.02}$ \\
 & & & & & 
	 $\log(l_{02})$ & -0.19 & $-0.18_{-0.01}^{+0.02}$ & $-0.18_{-0.02}^{+0.02}$ \\
\hline
\end{tabular}\\
Notice: The first column shows which parameter is listed, with $t_c$, $t_0$, $t_1$ and $\sigma_0$ in units of days, and 
with A, B and $LC_H$ in units of magnitudes. The second column, the third column and the fourth column show the determined 
parameters and corresponding 1$\sigma$ uncertainties for the first flares in gri-band and the second flare in r-band, 
respectively. The value marked with * means it fixed to be the measured value for the first flare. The sixth column shows 
which model parameter is listed by applications theoretical TDEs model, with $M_6$ in units of ${\rm 10^6{\rm M_\odot}}$, 
$M_*$ in units of ${\rm M_\odot}$, $t_{vs}$ in units of days. The seventh column shows the starting values of each parameter, 
firstly determined through the least-squares minimization technique. The last two colomns show the MCMC determined 
parameters with $M_{*1}$ different from $M_{*2}$ and with $M_{*1} = M_{*2}$ for the two flares, respectively.
\end{table}

	Based on the determined $LC_{k,TDE}(t)$, timescales of $t_{1/2,rise}$ and $t_{1/2,decline}$ can be measured in 
the two flares in \obj. Here, the half maximum of $LC_{k,TDE}(t)$ in magnitude space is determined by the minimum value 
of $LC_{k,TDE}(t)$ plus 0.7526mags ($2.5\log(2)$). The $t_{1/2,rise}$ and $t_{1/2,decline}$ in rest frame are 13$\pm$1days 
and 16$\pm$2days for the first flares in gri-band of \obj. The $t_{1/2,rise}$ and $t_{1/2,decline}$ in rest frame are 
12$\pm$1days and 19$\pm$3days for the second flare in the r-band. Here, the uncertainties of the timescales are simply 
estimated by considering minimum value of $LC_{k,TDE}(t)$ plus $2.5\log(2\pm0.2)$ to determine half-maximum positions. 
Then, left panel of Fig.~\ref{rd} shows the correlation between $t_{1/2,rise}$ and $t_{1/2,decline}$ for the first and 
second flares of \obj~ in this manuscript and the common 32 optical TDEs reported in \citet{yr23}, with Spearman Rank 
correlation coefficient 0.70 ($P_{null}\sim8\times10^{-6}$). The \obj~ following the strong linear correlation can be 
applied to support the first and the second flares of \obj~ are TDE related, similar to the other optical TDEs. Similar 
model functions are also applied to describe the two flares in the r-band light curve from the ZTF forced photometry in 
Appendix, indicating different sources of light curves have few effects on our final conclusions. Therefore, there are 
no further discussions on light curves from the ZTF forced photometry in this manuscript.

	Before proceeding further, one point should be noted. In our previous paper \citet{zh26}, common optical TDEs, 
such as the reported dozens of TDEs in \citet{yr23}, have the similar timescale ratio of $t_{1/2,rise}$ to $t_{1/2,decline}$, 
to support the linear correlation between $t_{1/2,rise}$ to $t_{1/2,decline}$ for optical TDEs. Meanwhile, in the Appendix 
of \citet{zh26}, we have discussed the different properties of $t_{1/2,rise}$ to $t_{1/2,decline}$ between optical TDEs 
and common SNs. Unfortunately, some SNs do have their light curves to simply follow the correlation between $t_{1/2,rise}$ 
and $t_{1/2,decline}$ for the TDEs. Therefore, we can not give a robust conclusion that an event following the correlation 
is absolutely related to a central TDE, but we can roughly and reasonably conclude that the event probably related to a 
central TDE is preferred.

	Meanwhile, based on the best descriptions, the period of the flares can be determined as 695$\pm$25 days in observer 
frame. And as shown in Fig.~\ref{lmc}, there are no flares around MJD-58000$\sim$655days, indicating the flare around 
MJD-58000$\sim$1350days as the first flare in a series of flares related to repeating TDEs in \obj. Then, the expected 
third and fourth flares should be around MJD-58000$\sim$2740days and 3450days. Due to lost of observational data points 
due to a gap caused by solar visibility constraints, the expected third flare around MJD-58000$\sim$2740days 
(marked by a dark green square in left panels of Fig.~\ref{lmc}) was not detected in gri-band. However, the 
fourth flare expected around Feb. 2027 (MJD-58000$\sim$3450days) should provide robust evidence to support the proposed 
repeating TDEs in \obj.

	Moreover, Based on the estimated BH mass $M_{BH}\sim1.3\times10^6{\rm M_\odot}$, the impact parameter $\beta$ 
of central proposed TDEs in \obj~ can be simply determined, to check whether the $\beta$ in \obj~ smaller than the critical 
values as discussed in \citet{gr13, lc20, sp24, ly25} for partial TDEs. Accepted the theoretical templates of the fallback 
material rates $\dot{M}(t_{fb}, \beta)$ related to TDEs, considering a main sequence star (mass 1${\rm M_\odot}$ and radius 
1${\rm R_\odot}$) disrupted by a central SMBH with mass $10^6{\rm M_\odot}$ as discussed in \citet{gr13, ref13, ref14}, 
expected time information $t$ and fallback material rate $\dot{M}_{fb}(t, \beta)$ of TDEs expected flares by a main-sequence 
star (mass $M_*$ in units of ${\rm M_\odot}$ and radius $R_*$ in units of ${\rm R_\odot}$) tidally disrupted by a central 
SMBH with mass $M_{BH}$ (in units of $10^6{\rm M_\odot}$) should be 
\begin{equation}
t~\sim~t_{fb}\times M_{BH}^{1/2}\times M_*^{-1}\times R_*^{3/2} \ \ \ \ \ \ \ \ \ \  
	\dot{M}_{fb}(t, \beta)~\sim~\dot{M}(t_{fb}, \beta)\times M_{BH}^{-1/2}\times M_*^{2}\times R_*^{-3/2}
\end{equation}.
Accepted the mass-radius relation in main sequence stars in \citet{ek18}, once given stellar mass $M_*$ and $\beta$, 
$\dot{M}_{fb}(t, \beta)$ can lead to measured time duration $t_{1/2}(M_*, \beta)$ of full width at half maximum. If 
determined $t_{1/2}(M_*, \beta)$ with a given $\beta$ to be equal to $t_{1/2, rise} + t_{1/2,decline}\sim30$days (the 
value in \obj), we can reasonably accept the $\beta$ for the flares in \obj. Based on discussions in \citet{bc24, pc24}, 
massive stars, mass larger than 1$M_\odot$, are statistically more likely to be partially disrupted. Then, assumed 
$M_*=1{\rm M_\odot}$ and $2{\rm M_\odot}$, right panel of Fig.~\ref{rd} shows the dependence of $t_{1/2}$ on $\beta$ 
through the $\dot{M}_{fb}(t, \beta)$ with $M_{BH}\sim1.3\times10^6{\rm M_\odot}$. The $\beta$ around 1.1 can lead to 
$t_{1/2}\sim30$days. Therefore, in \obj, the proposed rpTDEs can be reasonably accepted, with $\beta$ smaller than 
the critical value for partial TDEs. To detect the next flare around Feb. 2027 having the same partial TDEs properties 
should provide robust evidence to support the proposed rpTDEs.

	Furthermore, as discussed in \citet{zh25b} for the rpTDE candidate AT2020vdq, not common rpTDEs with the same 
stellar tidally disrupted twice but a binary star system tidally disrupted should be preferred in AT2020vdq. Therefore, 
it is necessary to check whether theoretical TDEs model applied to describe the two flares can lead to similar stellar 
properties related to the two flares in \obj. Hence, besides discussions on mathematical method determined variability 
properties of the flares, similar as what we have recently done in \citet{zh25a, zh25b}, the theoretical TDEs model well 
discussed in \citet{gr13, ref13, ref14} can be applied to describe the two flares in ZTF r-band by considering the 
following model parameters, central BH mass $M_{6}$ (in units of $10^6{\rm M_\odot}$), stellar mass $M_{*1}$ (stellar 
radius $R_{*1}$ determined by the mass-radius relation in \citealt{ek18}) of the star tidally disrupted for the first 
flare, stellar mass $M_{*2}$ (stellar radius $R_{*2}$) of the star tidally disrupted for the second flare, the viscos-delay 
timescales $t_{vs1}$ and $t_{vs2}$ for the first flare and the second flare, the impact parameters $\beta_1$ and $\beta_2$ 
for the two flares, the energy transfer efficiency $\eta$ around BH for the accretions around the central BH, the $R_{01}$, 
$l_{01}$ and $R_{02}$, $l_{02}$ as the photosphere power law constant and exponent in the blackbody photosphere as discussed 
in \citet{ref14} for the two flares. The apparent magnitude of host galaxy contributions has been determined as 18.94 in 
the r-band as shown in Fig.~\ref{lmc}. And due to large time gaps, the two flares can be considered as two independent 
tidal events. In other words, sum of two independent theoretical TDEs model expected events can be reasonably applied 
to describe the two flares in the r-band in \obj, without considering collision effects of the tidal debris of the 
two flares. Then, through the maximum likelihood method combined with the MCMC technique, Fig.~\ref{tde} shows the best 
descriptions ($\chi_1^2/dof_1=1643.38/858\sim1.91$) and corresponding 1RMS scatters to the two flares, and panels (a)-(g) 
of Fig.~\ref{par} show the MCMC technique determined posterior distributions of the 12 model parameters. Fig.~\ref{tde} 
shows the theoretical TDEs model expected evolutions of bolometric luminosity, radius and effective temperature of the 
assumed blackbody photoshperes for the two flares. Based on the results in bottom panels of Fig.~\ref{tde} (effective 
radius around $10^{14-15}{\rm cm}$ and effective temperature around $10^{4-5}{\rm K}$) and the panels from (a)-(g) of 
Fig.~\ref{par}, the determined model parameters for the two flares in \obj~ are common as the ones for the common optical 
TDEs as discussed in \citet{ref14}, to support that the best descriptions and the determined model parameters are 
reasonable in \obj.

	Based on the best descriptions, the determined stellar masses $M_{*1}\sim3.55\pm0.17{\rm M_\odot}$ and 
$M_{*2}\sim2.69_{-0.13}^{+0.18}{\rm M_\odot}$ are very different but impact parameters are almost the same for the 
two flares, with confidence level higher than 5$\sigma$ through Students t-statistic technique. The different $M_{*1}$ 
from $M_{*2}$ probably indicates two different stars disrupted for the two flares. Furthermore, based on the determined 
evolutions of bolometric luminosity (accretion rates), it can be estimated that the total output energy of the first 
flare is $1.12\times10^{52}{\rm erg/s}$, corresponding to the total accreted stellar mass about 0.093${\rm M_\odot}$ 
(with $\eta\sim0.066$ as listed in Table~\ref{a1}). The total accreted mass for the first flare is about 9times smaller 
than the stellar mass difference 0.86${\rm M_\odot}$ (3.55-2.69) between $M_{*1}$ and $M_{*2}$, probably indicating 
two stars disrupted for the two flares in \obj.

	Meanwhile, the theoretical TDEs model is re-applied but with $M_{*1} = M_{*2}$, in order to check whether 
the same individual star repeatedly tidally disrupted should be preferred. Fig.~\ref{tde} shows the best descriptions 
($\chi_2^2/dof_2=1648.10/859\sim1.92$) and corresponding 1RMS scatters to the two flares. And panels from (h)-(n) 
of Fig.~\ref{par} show the posterior distributions of the model parameters. The expected evolutions of bolometric 
luminosity, effective radius and effective temperature of the assumed blackbody photoshperes are also shown in bottom 
panels of Fig.~\ref{tde}. The same points can be found that the determined best descriptions and model parameters are 
reasonable, compared with those of the common TDEs in \citet{ref14}. Furthermore, the total output energy of the first 
flare is eatimated to be $1.09\times10^{52}{\rm erg/s}$, corresponding to the total accreted stellar mass about 
0.09${\rm M_\odot}$ (with $\eta\sim0.068$ as listed in Table~\ref{a1}. The total accreted mass for the first flare 
is only 2.4\% of the total stellar mass ($3.72{\rm M_\odot}$) of the tidally disrupted main-sequence star, similar 
as the recent results for partial TDEs in \citet{sp24}.

	Then, by F-test technique, we can check whether the model with different $M_{*1}$ from $M_{*2}$ can be preferred 
in \obj. Similar as what we have recently done in \citet{zh25c}, based on the $\chi^2$ and $dof$ for models with different 
considerations of the parameters, the calculated value $F_p$ is about 
$\frac{\frac{\chi_2^2 - \chi_2^1}{dof_2-dof_1}}{\chi_1^2/dof_1}\sim2.5$. Meanwhile, considering $dof_2-dof_1=1$ and 
$dof_1=858$ as the number of $dof$s of the F distribution numerator and denominator, the F distribution expected value 
with 2$\sigma$ confidence level is about 4, larger than $F_p\sim2.5$. Therefore, the theoretical TDEs model with different 
$M_{*1}$ from $M_{*2}$ is only preferred with confidence level smaller than 2$\sigma$. In other words, at current stage, 
the confidence level is not high enough to support $M_{*1}$ different from $M_{*2}$.

	Furthermore, in order to check the robustness of the smaller $\beta$ in AT2021mhg than critical value around 2, 
the same procedure above but with $\beta$ fixed to be 3 (larger than the critical value 2) is re-applied to described 
the two flares. However, with $\beta=3$, the determined BH mass to be far below $10^5{\rm M_\odot}$ with and without 
considering $M_{*1} = M_{*2}$, very different from the BH mass determined by M-sigma relation and reported in \citet{yr23}. 
Therefore, small $\beta$ around 0.9-1.1 is preferred in \obj.

	Based on the discussions above, the following three points can be found. First, the determined central BH mass is 
largely consistent with the M-sigma relation determined mass, to support the determined best descriptions are reasonable 
enough by the theoretical TDEs model. Second, the impact parameters are robust and around 0.9-1.1, to support central 
partial TDEs. Third, there are no clues enough to confirm the very different stellar masses for the two flares in \obj, 
however there are different properties around expected peak bright of the two flares with and without $M_{*1}=M_{*2}$. 

	Before ending the section, an additional point should be noted. It is hard to totally confirm the proposed rpTDEs 
in AT2021mhg were related to the same individual star repeated disrupted or related to a binary star system disrupted. 
However, considering the basically similar profiles of the first flare and the second flare, and considering the 
comparisons between the best descriptions to the two flares through the F-test technique, the rpTDEs of the same individual 
star should be preferred in \obj. Moreover, as discussed in \citet{bc25}, the somewhat different values of $t_{1/2,rise}$ 
and $t_{1/2,rise}$ in the two flares in \obj~ could be probably due to increased density of the star post-mass-loss (or 
different striped mass accreted for different flares, or different viscous-delayed effects) leading to not totally but 
basically similar flares. Once the detected next flare around Feb. 2027 had basically similar profiles as the first two 
falres, the proposed rpTDEs of the same star could be confirmed. 


\section{Conclusions}
\begin{itemize}
\item A re-brightened flare with 695days after the first flare can be confirmed in the ZTF r-band light curve in \obj~ which 
	has been classified a common optical TDE. Meanwhile, due to loss of observational data points, the second flares 
	can not be detected in ZTF gi-band.
\item Based on descriptions to the two flares, the re-brightened flare has similar variability timescales as those in 
	common optical TDEs, to support the second flare related to a central TDE in \obj.
\item Comparing with the timescales from the templates of fallback material rates of theoretical TDEs, the impact parameters 
	can be estimated to be around 1.1 for the two flares, to support the central partial TDEs for the two flares in \obj.
\item Through theoretical TDEs model, the two flares in \obj~ can be well described, if two individual stars tidally disrupted. 
	Especially considering the accreted total stellar mass and the mass difference between the two stars tidally disrupted, 
	the two flares should be not related to the same individual star repeated tidally disrupted.
\item Through theoretical TDEs model, the two flares in \obj~ can be well described, even considering intrinsically the same 
	individual star repeated tidally disrupted. Through F-test technique, the confidence level is only 2$\sigma$ to 
	support the results through the TDEs model with $M_{*1}$ different from $M_{*2}$.
\item Through theoretical TDEs model with or without $M_{*1}$ different from $M_{*2}$, the impact parameters can be determined 
	around 1.1 to re-confirm central partial TDEs in \obj~ for the two flares, and the model determined BH mass basically 
	consistent with the M-sigma relation determined BH mass can be applied to support that the results through theoretical 
	TDEs model are reasonable in \obj.
\item Through the high quality ZTF light curves, the flare around MJD-58000$\sim$1350days should be the first flare in a 
	series of flares (period about 695days) related to repeating TDEs in \obj. The next flare should appear in Feb. 
	2027, which will provide further clues to support or to be against the rpTDEs of the same individual star.
\end{itemize}

\begin{acknowledgements}
Zhang gratefully acknowledges the anonymous referee for giving us constructive comments and suggestions to greatly improve the paper. Zhang gratefully thanks the grant support from the HangJi Action Plan under the Guangxi Science 
and Technology Program 2026GXNSFDA00640018, and the support from NSFC-12373014 and 12173020 and from Guangxi Talent Programme 
(Highland of Innovation Talents). The manuscript has made use of the data from the ZTF (\url{https://www.ztf.caltech.edu/}), 
of the emcee package (\url{https://emcee.readthedocs.io/}).
\end{acknowledgements}

\appendix
\section{Light curves from ZTF forced photometry}

\begin{figure*}
\centering\includegraphics[width = \textwidth,height=3.75cm]{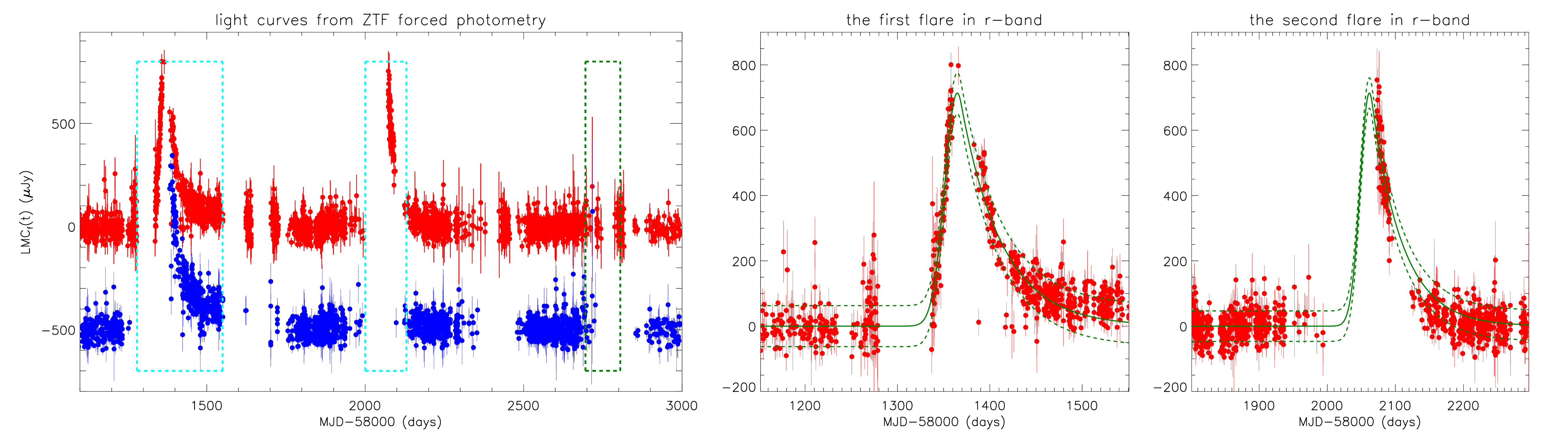}
\caption{Left panel shows the g-band (minus 500) and r-band light curves from the ZTF forced photometry. Middle panel and 
right panel show the best fitting results and corresponding 1RMS scatters to the two flares in r-band. Symbols and line 
styles have the same meanings as those in the left panels of Fig.~\ref{lmc}.}
\label{ap1}
\end{figure*}

	Left panel of Fig.~\ref{ap1} shows the gr-band light curves of \obj~ in flux space selected from ZTF forced 
photometry\footnote{https://ztfweb.ipac.caltech.edu/cgi-bin/requestForcedPhotometry.cgi}. Two flares at the same positions 
are apparent in the r-band, and only one flare is apparent in the g-band, same as the results from the ZTF cataloged 
photometry. Meanwhile, through the same functions of a Gaussian rise plus a power-law decay but in flux space, the best 
fitting results are determined with the same parameters of $t_0$, $t_c$, $t_1$, $\sigma_0$ as those applied to describe 
the flares in Fig.~\ref{lmc}. Therefore, light curves of \obj~ from both the ZTF forced photometry and the ZTF cataloged 
photometry lead to the same profiles of the flares, indicating few effects of different sources of light curves on our results.


\begin{thebibliography}{}
\bibitem[\protect\citeauthoryear{Bandopadhyay et al.}{2024}]{bc24}
Bandopadhyay, A.; Coughlin, E. R.; Nixon, C. J.; Pasham, D. R., 2024, ApJ, 974, 80
\bibitem[\protect\citeauthoryear{Bandopadhyay et al.}{2025}]{bc25}
Bandopadhyay, A.; Coughlin, E. R.; Nixon, C. J., 2025, ApJ, 987, 16
\bibitem[\protect\citeauthoryear{Bao et al.}{2024}]{bd24}
Bao, D. W.; Guo, W. J.; Zhang, Z. X.; et al. 2024, ApJ, 977, 279
\bibitem[\protect\citeauthoryear{Bellm et al.}{2019}]{ref8}
Bellm, E. C.; Kulkarni, S. R.; Barlow, T.; et al., 2019, PASP, 131, 068003
\bibitem[\protect\citeauthoryear{Chu et al.}{2021}]{cd21}
Chu, M.; Dahiwale, A.; Fremling, C., 2021, TNSCR, 2021-2672, 1
\bibitem[\protect\citeauthoryear{Dekany et al.}{2020}]{ref9}
Dekany, R.; Smith, R. M.; Riddle, R.; et al., 2020, PASP, 132, 038001
\bibitem[\protect\citeauthoryear{Dong et al.}{2016}]{ds16}
Dong, Subo; Shappee, B. J.; Prieto, J. L.; et al., 2016, Science, 351, 257
\bibitem[\protect\citeauthoryear{Eker et al.}{2018}]{ek18}
Eker, Z.; Bakis, V.; Bilir, S.; et al., 2018, MNRAS, 479, 5491
\bibitem[\protect\citeauthoryear{Foreman-Mackey et al.}{2013}]{fh13}
Foreman-Mackey, D.; Hogg, D. W.; Lang, D.; Goodman, J., 2013, PASP, 125, 306
\bibitem[\protect\citeauthoryear{Goicovic et al.}{2019}]{gs19}
Goicovic, F. G.; Springel, V.; Ohlmann, S. T.; Pakmor, R., 2019, MNRAS , 487, 981 
\bibitem[\protect\citeauthoryear{Guillochon \& Ramirez-Ruiz}{2013}]{gr13}
Guillochon, J.; Ramirez-Ruiz, E., 2013, ApJ, 767, 25
\bibitem[\protect\citeauthoryear{Guillochon et al.}{2014}]{ref13}
Guillochon, J.; Manukian, H.; Ramirez-Ruiz, E., 2014, ApJ, 783, 23
\bibitem[\protect\citeauthoryear{Ji et al.}{2025}]{jw25}
Ji, S.; Wang, Z.; Zhu, L.; Geier, S.; Gupta A. C., 2025, ApJ, 991, 20
\bibitem[\protect\citeauthoryear{Kormendy \& Ho}{2013}]{kh13}
Kormendy, J.; Ho, L. C., 2013, ARA\&A, 51, 511
\bibitem[\protect\citeauthoryear{Law-Smith et al.}{2020}]{lc20}
Law-Smith, J. A. P.; Coulter, D. A.; Guillochon, J.; Mockler, B.; Ramirez-Ruiz, E., 2020, ApJ, 905, 141 
\bibitem[\protect\citeauthoryear{Leloudas et al.}{2016}]{lf16}
Leloudas, G.; Fraser, M.; Stone, N. C.; et al., 2016, Nature Astronomy, 227, 1
\bibitem[\protect\citeauthoryear{Lin et al.}{2024}]{lw24}
Lin, Z.; Jiang, N.; Wang, T.; et al. 2024, ApJL, 971, L26
\bibitem[\protect\citeauthoryear{Liu et al.}{2025}]{ly25}
Liu, C.; Yarza, R.; Ramirez-Ruiz, E., 2025, ApJ, 979, 40
\bibitem[\protect\citeauthoryear{Liu et al.}{2023}]{lr23}
Liu, Z.; Malyali, A.; Krumpe, M.; et al. 2023, A\&A, 669, A75
\bibitem[\protect\citeauthoryear{Liu et al.}{2024}]{lr24}
Liu, Z.; Ryu, T.; Goodwin, A. J.; et al. 2024, A\&A, 683, L13
\bibitem[\protect\citeauthoryear{Mandel \& Levin}{2015}]{ml15}
Mandel, I.; Levin, Y., 2015, ApJL, 805, L4
\bibitem[\protect\citeauthoryear{Makrygianni et al.}{2025}]{ma25}
Makrygianni, L.; Arcavi, I.; Newsome M.; et al., 2025, ApJL, 987, L20
\bibitem[\protect\citeauthoryear{Malanchev et al.}{2023}]{mk23}
Malanchev, K.; Kornilov, M. V.; Pruzhinskaya, M. V.; et al., 2023, PASP, 135, 024503
\bibitem[\protect\citeauthoryear{Masci et al.}{2023}]{ml23}		
Masci, F. J.; Laher, R. R.; Rusholme, B.; et al., 2023, arXiv:2305.162792
\bibitem[\protect\citeauthoryear{Mockler et al.}{2019}]{ref14}
Mockler, B.; Guillochon, J.; Ramirez-Ruiz, E., 2019, ApJ, 872, 151
\bibitem[\protect\citeauthoryear{Pasham et al.}{2024}]{pc24}
Pasham, D.; Coughlin, E. R.; Guolo, M.; et al., 2024, ApJL, 971, L31
\bibitem[\protect\citeauthoryear{Payne et al.}{2021}]{ps21}
Payne, A. V.; Shappee, B. J.; Hinkle, J. T.; et al., 2021, ApJ, 910, 125
\bibitem[\protect\citeauthoryear{Payne et al.}{2023}]{ps23}
Payne, A. V.; Auchettl, K.; Shappee, B. J.; et al. 2023, ApJ, 951, 134
\bibitem[\protect\citeauthoryear{Ryu et al.}{2020}]{ry20}
Ryu, T.; Krolik, J.; Piran, T.; Noble, S. C., 2020, ApJ , 904, 100
\bibitem[\protect\citeauthoryear{Sharma et al.}{2024}]{sp24}
Sharma, M.; Price, D. J.; Heger, A., 2024, MNRAS, 32, 89
\bibitem[\protect\citeauthoryear{Somalwar et al.}{2025}]{sr25}
Somalwar, J. J.; Ravi, V.; Yao, Y.; et al., 2025, ApJ, 985, 175
\bibitem[\protect\citeauthoryear{Sun et al.}{2025}]{sj25}
Sun, J.; Guo, H.; Gu, M.; et al. 2025, ApJ, 982, 150
\bibitem[\protect\citeauthoryear{Sun et al.}{2025}]{sj24}
Sun, L.; Jiang, N.; Dou, L.; et al., 2024, A\&A, 692, 262
\bibitem[\protect\citeauthoryear{Yao et al.}{2023}]{yr23}
Yao, Y.; Ravi, V.; Gezari, S.; et al. 2023, ApJL, 955, L6
\bibitem[\protect\citeauthoryear{Yao et al.}{2025}]{yr25} 
Yao, Y.; Chornock, R.; Ward, C.; et al., 2025, ApJL, 985, L48
\bibitem[\protect\citeauthoryear{Wang et al.}{2026}]{ww26}
Wang, Y.; Wang, T.; Huang, S.; et al., 2026, Science Bulletin, 71, 4645
\bibitem[\protect\citeauthoryear{Wevers et al.}{2023}]{wc23}
Wevers, T.; Coughlin, E. R.; Pasham, D. R.; et al., 2023, ApJL, 942, L33
\bibitem[\protect\citeauthoryear{Zhang}{2025a}]{zh25a}
Zhang, X. G., 2025a, MNRAS Letters, 542, 169, arXiv:2507.14428
\bibitem[\protect\citeauthoryear{Zhang}{2025c}]{zh25c}
Zhang, X. G., 2025b, A\&A Letters, 704, L9, arXiv:2511.09304
\bibitem[\protect\citeauthoryear{Zhang}{2026a}]{zh25b}
Zhang, X. G., 2026a, ApJ, 997, 186, arXiv:2512.09204
\bibitem[\protect\citeauthoryear{Zhang}{2026b}]{zh26}
Zhang, X. G., 2026b, A\&A Letters, 708, L20, arXiv:2603.27897
\end{thebibliography}
\end{document}